\documentclass[11pt,a4paper]{article}

\usepackage[margin=1in]{geometry}
\usepackage[utf8]{inputenc}
\usepackage[T1]{fontenc}
\usepackage{amsmath,amssymb,amsfonts}
\usepackage{graphicx}
\usepackage{subcaption}
\usepackage{authblk}
\usepackage[hidelinks]{hyperref}
\usepackage{xcolor}
\usepackage{cite}
\usepackage{booktabs}
\usepackage{float}
\usepackage{siunitx}

\title{\textbf{Multifunctional Synaptic Learning and Neuromorphic Computing Using Sol-Gel-Derived VO$_2$-Based Memristive Devices}}

\author[1,2]{Koushik Mondal\thanks{These authors contributed equally to this work.}}

\author[1]{Pawan Kumar Ojha$^{*}$}

\author[1,2]{Dip Manna}

\author[3]{Subhajit Karmakar}

\author[4]{Prasanta Karmakar}

\author[1]{Supratic Chakraborty\thanks{Corresponding author: supratic.chakraborty@sinp.ac.in}}

\affil[1]{Saha Institute of Nuclear Physics, Kolkata, West Bengal, India}

\affil[2]{Homi Bhabha National Institute, Mumbai, Maharashtra, India}

\affil[3]{University Science Instrumentation Centre, The University of Burdwan, Burdwan, West Bengal, India}

\affil[4]{Variable Energy Cyclotron Centre, Kolkata, West Bengal, India}

\date{}

\begin{document}

\maketitle

\begin{abstract}

Neuromorphic devices with the ability to mimic synaptic plasticity and associative learning of the human brain offer promising opportunities for design and fabrication of artificial intelligence-based hardware system. In this work, Ag/VO$_2$/Si devices are investigated for resistive switching and neuromorphic applications where VO$_2$ thin-films were grown using sol-gel route. The device exhibits bipolar analog resistive switching under consecutive voltage sweeps with SET and RESET transitions occurring under negative and positive bias, respectively. The switching characteristics remain reproducible over 200 cycles while retention measurements demonstrate stable high- and low-resistance states for 3000 s. Analysis of the conduction mechanism indicates a transition from ohmic to trap-controlled space-charge-limited conduction in the high-resistance state whereas the low-resistance state exhibits space-charge-limited and near-ohmic conduction regimes. Furthermore, the device emulates most of the important synaptic functionalities e.g. long-term potentiation and depression and paired-pulse facilitation (PPF). The PPF response exhibits a gradual decrease with increasing interpulse interval and follows a single exponential relaxation behaviour with a characteristic time constant of 173.34 ms . The device is also able to demonstrates Pavlovian associative conditioning property where repeated pairing of electrical stimuli enhances the response of the previously neutral stimulus. These results highlight the potential of the sol-gel-grown VO$_2$ thin-film as the active layer in Ag/VO$_2$/Si device to mimic different properties signal conduction in neurons in human brain in a single device platform offering prospects for neuromorphic computing systems.
\end{abstract}

\vspace{5pt}


\section{Introduction}

The human brain is an exceptionally efficient information processing system capable of learning, memory formation, pattern recognition and adaptive decision making with remarkably low energy consumption. These capabilities originate from the highly interconnected network of neurons and synapses where neurons process and transmit information through electrochemical signals while synapses regulate the communication strength between the neighbouring neurons. The biological synapses able to modify their connection strength in response to neuronal activity also known as synaptic plasticity play a fundamental role in learning and memory formation  \cite{hebb, bi}. Inspired by these biological mechanisms neuromorphic computing has been an active field of research in recent times aiming to mimic the information processing capabilities of the human brain using electronic hardware \cite{mead, furber}. Unlike the existing von Neumann computing architectures having physically separated memory and processing units, neuromorphic systems aim to get memory as well as computation within the same hardware elements. This approach can potentially minimize data transfer latency and energy consumption making it particularly attractive for emerging applications involving artificial intelligence (AI), the Internet of Things (IoT), and edge computing \cite{furber, mohanan}.

Considering the above, principles of resistive switching (RS) phenomena have attracted considerable attention as a capable approach for developing next generation non-volatile memory and neuromorphic computing devices \cite{brivio, lelmini}. RS refers to the electrical resistance modulation of an active material under an externally applied electric field in a reversible manner allowing information to be stored in distinct high resistance state (HRS) and low resistance state (LRS) configurations. Based on the switching properties, RS is generally divided into two categories namely, digital and analog switching. Digital RS shows a sudden current jump from the HRS to LRS that is generally associated with the formation and rupture of conductive pathways whereas analog RS shows gradual and continuous modulation of the device conductance through multiple intermediate resistance states \cite{waser, islam}. The latter is particularly important for neuromorphic applications as the continuously tunable conductance can represent the synaptic weight of an artificial neural network (ANN). Furthermore, the non-volatility, fast read operation, write operation, higher endurance, longer retention, lower power consumption and excellent operational stability are desirable characteristics for realizing reliable resistive-memory devices \cite{brivio, lelmini}. These properties together with their relatively simple device architecture and potential for high-density integration make resistive-switching devices promising candidates for future memory and brain-inspired electronic systems.

Among the various materials investigated for RS applications transition-metal oxides have emerged as attractive candidates because of their versatile electronic structures, chemical stability and defect-sensitive transport properties \cite{waser, bjchoi}. The electrical resistance of these materials may be modified by several mechanisms including migration of oxygen vacancies, trapping and detrapping of charges, modulation of interfacial potential barriers and the conductive filaments formation or rupture \cite{bjchoi, son, hdu}. In particular, oxygen vacancies play a pivotal role in the electronic and transport properties of oxide-based devices as their redistribution modifies the local conductivity under the application of electric field and facilitates resistance state transitions. Depending on the material composition, electrode configuration and defect distribution, these processes can produce either abrupt or gradual conductance modulation. Consequently, appropriate control over the defect chemistry and microstructure of transition-metal oxides provides an effective route for tailoring their resistive-switching characteristics and synaptic functionalities.

Among the different transition-metal oxides vanadium dioxide (VO$_2$) has attracted particular interest because of its strongly correlated electronic properties and characteristic metal--insulator transition (MIT). Vanadium oixde (VO$_2$) undergoes a reversible structural and electronic phase transition from a low-temperature insulating monoclinic to a high-temperature metallic rutile  phase at approximately 340 K (67 $^\circ$C)\cite{koushik, morin, jeongj}. This transition is accompanied by a substantial change in its electrical conductivity making VO$_2$ an interesting material for electrical switching and memory applications. In addition to its intrinsic phase transition behaviour, the electronic properties of VO$_2$ are strongly influenced by its oxygen stoichiometry and vanadium oxidation states. In stoichiometric VO$_2$, vanadium predominantly exists in the V$^{4+}$ oxidation state whereas oxygen deficiency can modify the local charge balance and introduce additional defect states through changes in the relative concentrations of V$^{3+}$ and V$^{4+}$ species\cite{jpark, amoatti}. Such defect-related modifications influences carrier concentration, charge transport and conductive pathways formation within the oxide film. Previous investigations have demonstrated that oxygen vacancy engineering can significantly influence the MIT and resistive-switching properties of VO$_2$-based devices \cite{jpark, amoatti, scheng, kmondal}. The coexistence of oxygen vacancy mediated transport and the intrinsic MIT, therefore, provides an additional degree of freedom for controlling the electrical response of VO$_2$-based devices.

Further, VO$_2$-based devices have also attracted considerable attention in neuromorphic computing applications owing to their electrical and thermally driven switching characteristics. Ekinci \textit{et al.} demonstrated synaptic properties in VO$_x$-based memristive devices that includes spike timing dependent plasticity (STDP), paired pulse facilitation (PPF), long term potentiation (LTP) and long term depression (LTD) wherein the influence of oxide layer thickness and oxygen vacancies on synaptic behaviour are evident \cite{ekinci}. In another study, Yuan \textit{et al.} developed a calibratable spike-based sensory neuron using epitaxial VO$_2$ \cite{yuan}. Recently, Ding \textit{et al.} demonstrated a single volatile VO$_2$ memristor capable of supporting multiple neuromorphic functions namely, Pavlovian associative learning and artificial nociception \cite{ding}. These studies highlight the potential of VO$_2$-based devices for integrating synaptic functions, sensory perception, learning and information processing within compact neuromorphic hardware platforms.
The electrical and structural properties of VO$_2$ thin-films are strongly dependent on the deposition technique and processing conditions. Several deposition techniques including pulsed laser deposition (PLD), reactive radio-frequency (RF) magnetron sputtering, chemical vapour deposition and atomic layer deposition have been employed to prepare VO$_2$ thin films with controlled composition, thickness and microstructure \cite{prasadam, wlee, ryu}. Although these techniques provide substantial control over film growth, they generally require specialized deposition systems and in many cases, vacuum-based processing environments. In this regard solution-based synthesis approaches offer an alternative route for the fabrication of oxide thin films. Among these approaches, the sol--gel method has received considerable attention because of its relatively low processing cost, simple experimental requirements, compositional flexibility and compatibility with coating techniques such as spin coating and dip coating \cite{cjb, jpark}. The method also provides opportunities to control the precursor composition and processing conditions thereby influencing the resulting film properties. However, the synthesis of phase pure VO$_2$ through solution-based processing still remains a challenging one because of multiple oxidation states of vanadium and the sensitivity of phase formation to precursor chemistry and thermal treatment. Previous studies have indicated the significance of controlling the oxidation state and processing conditions during the preparation of solution-processed vanadium oxide thin films \cite{jpark}. Therefore, careful optimization of solution preparation, deposition and annealing conditions is essential to obtain VO$_2$ thin films with suitable structural and electrical properties.

Although the RS properties of VO$_2$-based devices have been investigated using different physical deposition techniques \cite{amoatti, scheng, kmondal}, further exploration of solution-derived VO$_2$ active layers is important for developing comparatively simple and cost-effective fabrication approaches. In particular, understanding the relationship among the chemical states, structural properties and electrical response of sol--gel-derived VO$_2$ films is essential for evaluating their suitability for resistive-memory and neuromorphic applications. 

In this work, we have investigated the electrical and RS characteristics of Ag/VO$_2$/n$^{++}$-Si device where sol--gel-derived VO$_2$ thin-film is used as the active layer. The VO$_2$ active layer is prepared using a solution-based sol--gel route, followed by the fabrication of the device using Ag and heavuly doped Si as the top and bottom electrodes, respectively. The structural, morphological and chemical properties of the prepared film are examined using appropriate characterization techniques whereas its electrical response is investigated through current--voltage measurements. Particular attention is given to the switching characteristics and conductance modulation under electrical stimulation. Furthermore, different synaptic functionalities of the device are explored through pulse-based electrical measurements to assess its potential for artificial synapses and neuromorphic information processing.

\section{Experimental Methodology}

VO$_2$ thin films were prepared using vanadium pentoxide (V$_2$O$_5$), oxalic acid
(C$_2$H$_2$O$_4$·2H$_2$O), and poly(vinylpyrrolidone) (PVP; (C$_6$H$_9$NO)$_n$)
as the precursor materials. The resulting precursor solution was spin-coated onto n$^{++}$-
Si substrates and subsequently subjected to thermal treatment under an inert atmosphere to
obtain the desired VO$_2$ phase.  A 15 mL aqueous precursor solution was
prepared by dissolving 1.81 g of V$_2$O$_5$ and 2.5 g of H$_2$C$_2$O$_4$·2H$_2$O,
followed by continuous stirring at 80 °C for 60 min. Subsequently, 0.1 g of PVP was added to the solution and stirred at room temperature for an additional 40 min, yielding a viscous precursor sol. Prior to spin coating, the precursor solution was passed through a syringe filter to remove undesirable agglomerates and particulate impurities, thereby improving the
homogeneity of the deposited films. n$^{++}$-type (100)-oriented Si substrates were initially cleaned with a NH$_4$OH solution and thoroughly rinsed with deionized (DI) water. The substrates were subsequently ultrasonicated sequentially in DI water, acetone, and isopropanol for 20 min each. A final plasma-cleaning step was performed to remove residual organic contaminants using O$_2$ plasma to enhance the surface hydrophilicity. The filtered precursor solution was then spin-coated onto the cleaned Si substrates at 3500 rpm for 40 s. The as-deposited films were prebaked on a hot plate at 100 °C for 5 min in air and subsequently annealed at 550 °C for 3 h under flowing Ar (300 sccm), using a heating rate of 10 °C min$^{-1}$. The reduction reaction may be expressed as,
\begin{equation}
\mathrm{V_2O_5 + 3H_2C_2O_4 \rightarrow 2VO(C_2O_4) + 3H_2O + 2CO_2 \uparrow}
\end{equation}
In this process, oxalic acid functions as the reducing agent, whereas PVP promotes the
nucleation and subsequent growth of the VO$_2$ nanostructures. The overall reconstructive
reaction can therefore be represented as:
\begin{equation}
\mathrm{2VOC_2O_4 \rightarrow 2VO_2 + 3CO_2 \uparrow}
\end{equation}
During annealing, the evolved CO$_2$, together with volatile species originating from PVP and residual moisture, is continuously removed from the reaction environment by the flowing Ar atmosphere.  The physical characterization of the samples were carried out by using Rikagu make grazing incidence x-ray reflectivity (GIXRR) and diffraction (GIXRD), VSW make x-ray photoelection spectrocopy (XPX) and Zeiss make field emmission scanning electron microscope (FE-SEM). The GIXRR date was grabbed from 0 to 10$^\circ$. In GIXRD studies, the incident angle for GIXRD was fixed at 1$^\circ$ and data was taken up to 80$^\circ$ . During XPS measurements, a chamber vaccum of 5$\times$10$^{-9}$ mB was maintained. A hemispherical analyzer with 150 mm diameter and pass energy of 20 eV were used to analyze the photoelectrons. For electrical characterization, circular Ag electrodes were deposited onto the VO$_2$ films by electron-beam evaporation and patterned to get top electrodes. Normal and pulse I--V measurements were performed by Keithley make 2636B source meter.

\section{Results and Discussion}

\subsection{Structural and Morphological Characterization}

\begin{figure}[t]
    \centering
    \includegraphics[width=\columnwidth]{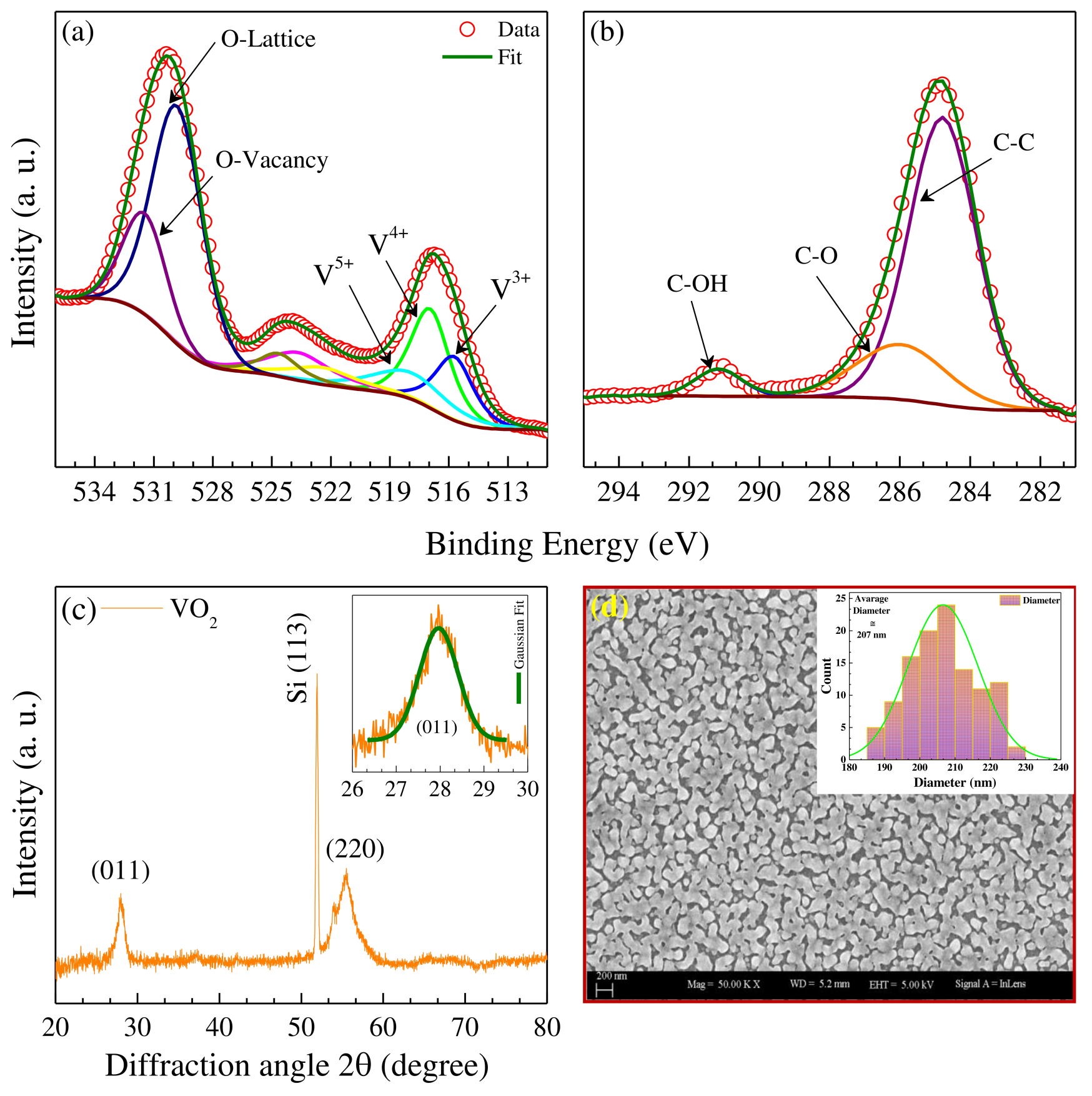}
    \caption{(a) High-resolution XPS spectra of O~1s and V~2p, showing the contributions from lattice oxygen, oxygen vacancies and different vanadium oxidation states; (b) C~1s XPS spectrum with the fitted C--C, C--O, and C--OH components; (c) XRD pattern of the VO$_2$ thin film, with the Gaussian fit of the (011) reflection shown in the inset; and (d) SEM image of the film surface with the grain-size distribution shown in the inset.}.
    \label{fig:XPS}
\end{figure}

Figure~\ref{fig:XPS}(a), (b) depicts the XPS spectra of the sol-gel grown VO$_2$ thin filmVO$_2$ film where open circles and solid lines indicate experimental data and  fitted spectra, respectively.  The spectra were acquired using a monochromatic Al K$_\alpha$ source with 1486.6 eV photon energy. Figure~\ref{fig:XPS}(a) shows the high-resolution (HR) XPS spectra of the VO$_2$ thin film highlighting the V~2p and O~1s core-level regions. The C~1s peak at $\sim$ 284.8~eV was used for the reference for calibration of binding energy  \cite{cref}. The core-level spectra deconvolution  was performed with the help of CasaXPS software where Shirley background and mixed Gaussian--Lorentzian (GL) line shapes were used for basline correction and fitting of XPS spectra . In particular, GL(70) and GL(30) line shapes were employed for fitting the V~2p and O~1s components, respectively to identify different oxidation states of vanadium and the corresponding oxygen bonding environments\cite{f}. During V 2p fitting, the spin--orbit splitting between the V 2p$_{3/2}$ and V 2p$_{1/2}$ components was fixed at 7.0 eV whereas the 2:1 area ratio was maintained between V 2p$_{3/2}$ and V 2p$_{1/2}$ components \cite{w, k}. The V 2p spectrum exhibits the characteristic spin orbit splitting of V 2p$_{3/2}$ and V 2p$_{1/2}$ components. Deconvolution of V 2p$_{3/2}$ region reveals the coexistence of three  oxidation states of vanadium namely, V$^{3+}$, V$^{4+}$ and V$^{5+}$ at binding energies of $\sim$ 515.7, 517.1, and 517.9 eV, respectively  \cite{j, g1}. The V$^{4+}$ component represents the characteristic VO$_2$ oxidation state of vanadium whereas the simultaneous presence of V$^{3+}$ and V$^{5+}$ indicates the existence of mixed vanadium valence states within the sol--gel-derived film. Such mixed-valence states suggest local deviations from an ideal V$^{4+}$ chemical environment due to introduction of localized electronic states influencing the transport properties of the film. The deconvoluted O 1s spectrum contains two distinct components; one centered at $\sim$ 529.7 eV is attributed to lattice oxygen (O$^{2-}$) connected with V--O bonding \cite{g1} in the VO$_2$ lattice whereas another one located $\sim$ 530.9 eV is considered as non-lattice or defect related oxygen species \cite{kfu}. The presence of higher binding energy component indicates a non ideal local oxygen coordination environment within the film. This observation is consistent with the mixed vanadium valence states identified from the V 2p spectrum. The combined V 2p and O 1s studies, therefore, reveal that the sol--gel grown VO$_2$ film is predominantly characterized by V$^{4+}$ chemical state accompanied by V$^{3+}$ and V$^{5+}$ contributions and defect related oxygen species. The coexistence of V$^{3+}$ and V$^{5+}$ alongside the dominant V$^{4+}$ state can be attributed to partial charge redistribution ($V^{4+} \rightleftharpoons V^{3+}/V^{5+}$) within the VO$_2$ lattice giving rise to mixed valence vanadium oxygen environments \cite{ojha}. The coexistence of these mixed valence and oxygen related defect states  creates localized sites responsible for carrier transport playing an important role in the RS and subsequent synaptic properties of the sol--gel-based VO$_2$-based devices. Figure~\ref{fig:XPS}(b) presents the high-resolution C 1s XPS spectrum of the film. The spectrum was deconvoluted into three components with the dominant peak at 284.6 eV identified as C--C bond \cite{b} and the components at 285.9 and 291.1 eV are assigned to C--O and C--OH species, respectively \cite{aroy}. The observed components suggest the presence of carbon-containing species on the film surface.

Figure~\ref{fig:XPS}(c) shows the grazing angle x-ray diffraction (GIXRD) pattern of the VO$_2$ thin film at room temperature. The diffraction profile exhibits distinct reflections at $2\theta \approx 27.93^\circ$ and $55.5^\circ$ and are indexed to (011) and (220) planes, respectively of monoclinic VO$_2$ (M1) [JCPDS No. 82--0661]. The strong intensity of the (011) reflection compared with the (220) reflection indicates a preferential orientation of the VO$_2$ crystallites along the (011) direction. No additional peaks of other phases namely, V$_2$O$_5$ or V$_2$O$_3$ are observed within the measurement range suggesting formation of predominantly monoclinic VO$_2$. The diffraction feature at $2\theta \approx 51.9^\circ$ is attributed to the Si (113) substrate reflection. The full width at half maximum (FWHM) of the VO$_2$ (011) reflection measured as $1.03^\circ$ corresponds to an crystallite size of $\sim$ $8.29$ nm estimated using the Scherrer equation. The estimated interplanar spacing of $\sim$ $3.26$ \AA~is consinant with the characteristic monoclinic VO$_2$ (011) lattice spacing. The observation of the characteristic monoclinic M1 reflections at room temperature confirms presence of the insulating monoclinic phase of VO$_2$ causes a structural basis for investigating its subsequent temperature- and electrically induced insulator-to-metal transition properties. Further, scanning electron microscopy (SEM) technique was employed to investigate the surface morphology of the VO$_2$ thin film. Figure~\ref{fig:XPS}(d) presents the top view of the film whereas the inset shows the corresponding grain size distribution using ImageJ software. The measured grain sizes were statistically analysed using a Gaussian distribution yielding an average grain diameter of about $207$ nm. The SEM micrograph reveals a dense granular morphology comprising closely packed and irregularly shaped surface features suggesting the growth of a compact film. The observed morphological inhomogeneity may introduce local variations in surface geometry. In the Ag/VO$_2$/n$^{++}$-Si device such geometric variations in conjunction with defect related electronic states may contribute to spatially non-uniform current transport and localized conduction during resistive switching.

\subsection{Electrical Switching Characteristics}

\begin{figure}[t]
    \centering
    \includegraphics[width=0.6\textwidth]{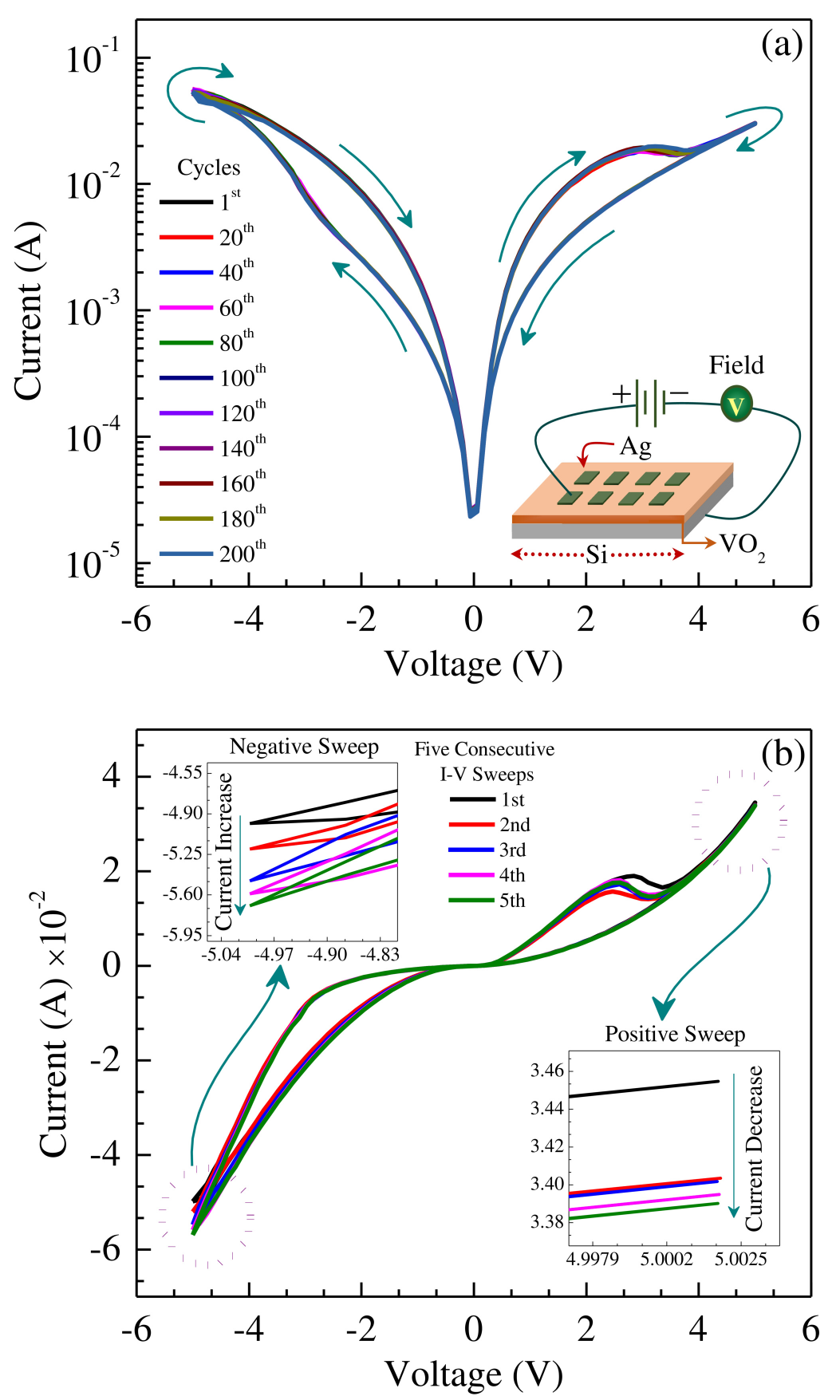}
    \caption{(a) Bipolar resistive switching characteristics of the Ag/VO$_2$/Si device over 200 consecutive switching cycles. (b) I--V characteristics measured during five consecutive voltage sweeps, with the negative- and positive-bias regions highlighted in the insets.}
    \label{fig:IV}
\end{figure}

Figure~\ref{fig:IV} shows the room temperature current--voltage ($I$--$V$) characteristics of the Ag/VO$_2$/n$^{++}$-Si device. The sweeping voltage follows the sequence as 0~V $\rightarrow$ $-5$~V $\rightarrow$ +5~V $\rightarrow$ 0~V for 200 consecutive cycles to investigate the RS behavior and its cycle-to-cycle reproducibility. The device shows a clear bipolar switching response and the conductance of the VO$_2$ film can be reversibly modulated by the changing polarity of the applied electric field. Under negative voltage sweep, a progressive increase in current is observed indicating a transition towards low-resistance state (LRS). Upon reversing the voltage sweeping direction, the current gradually decreases leading to the transition towards high-resistance state (HRS). The gradual nature of both the SET and RESET processes indicates an analog modulation of the device conductance rather than an abrupt digital switching process. The switching behavior remains highly reproducible over 200 consecutive voltage sweep cycles as evident from the closely overlapped $I$--$V$ characteristics in Figure~\ref{fig:IV}(a). The current at the negative voltage region progressively increases during the negative sweep whereas decrease in current is observed during the reverse sweep direction confirming the polarity dependent and reversible nature of the conductance modulation. To further examine the short term cycle-to-cycle stability, five consecutive $I$--$V$ sweeps are presented in Figure~\ref{fig:IV}(b). The curves exhibit similar switching characteristics with only a small variation in the current response from one cycle to another. The enlarged negative and positive voltage regions shown in the corresponding insets clearly demonstrate gradually increasing and decreasing current during the SET and RESET processes, respectively. The observed bipolar and gradual switching behavior is associated with the field driven redistribution of electrically active defects and the consequent modulation of conductive pathways within the VO$_2$ layer. Under negative bias, the applied electric field promotes formation or enhancement of conductive pathways resulting in an increase in current. Reversal of the electric field partially disrupts or weakens these pathways leading to a reduction in current and recovery of the HRS. The gradual evolution of the conductance during both voltage polarities is particularly advantageous for neuromorphic applications because it enables continuous modulation of the device conductance through electrical stimulation.

\subsection{Conduction mechanism analysis and device stability test}
\begin{figure}[t]
    \centering
    \includegraphics[width=\columnwidth]{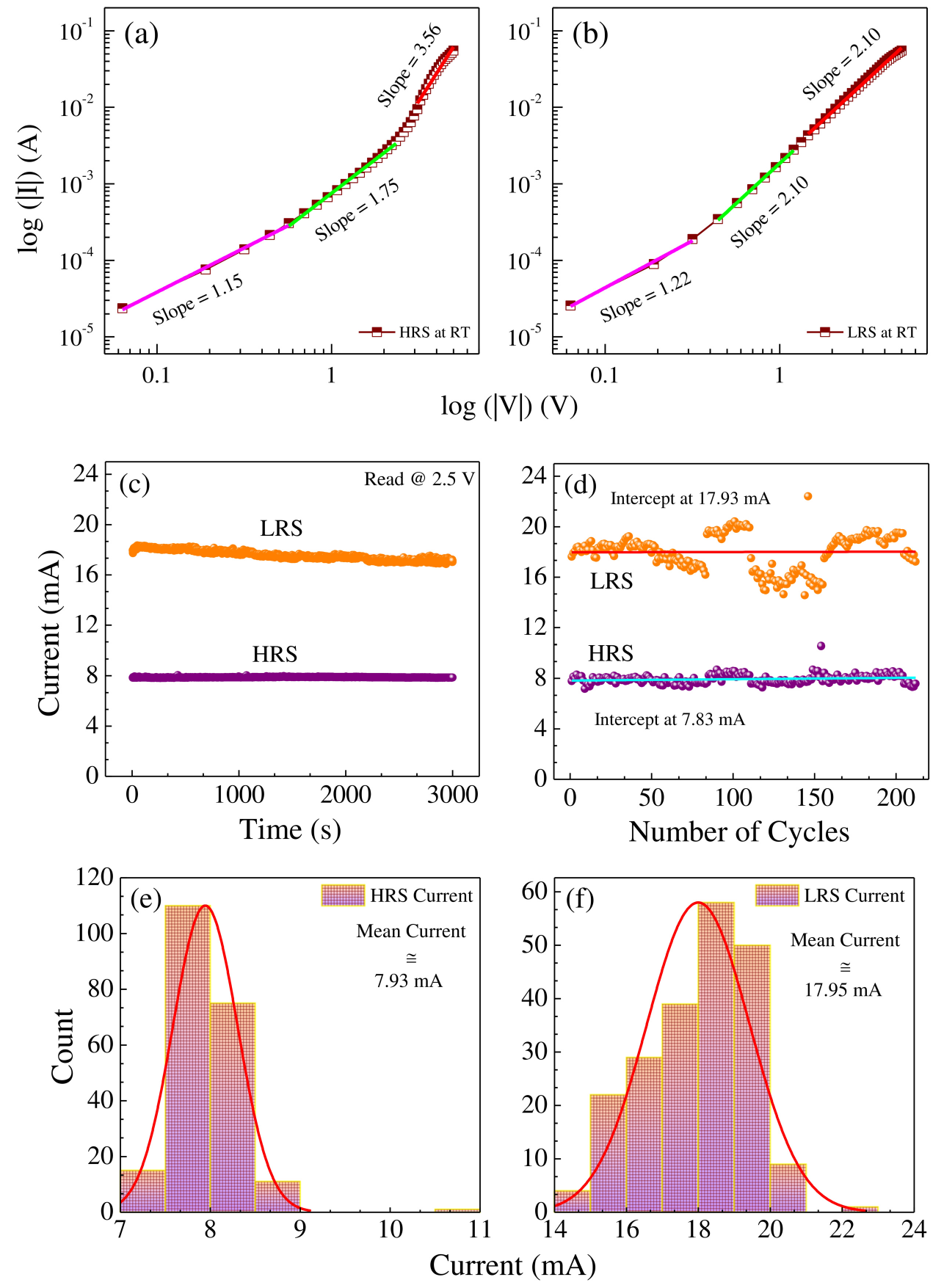}
    \caption{(a,b) Double-logarithmic I--V plots for the HRS and LRS, respectively, showing the different conduction regimes. (c) Retention characteristics of the HRS and LRS measured at a constant read voltage of 2.5 V for 3000 s. (d) Endurance characteristics over 200 consecutive switching cycles, showing the SET and RESET currents. (e,f) Current distributions of the HRS and LRS, respectively with Gaussian fits and the corresponding mean current values.}
    \label{fig:CM}
\end{figure}

The mechanism of charge transport across the VO$_2$ may further be understood from the $\log I-\log V$, shown in Fig.~\ref{fig:CM}(a) and Fig.~\ref{fig:CM}(b). The validity of Schottky and Poole--Frenkel emission models was checked using $\log I\propto V^{0.5}$ and $\log(I/V) \propto V^{0.5}$ plots, respectively \cite{ee}. However, the experimental data does not show satisfactory linear behaviour in support of either of these models and, therefore, these mechanisms are not considered here as the dominant conduction processes. Consequently, the conduction behaviour was further analyzed using the ohmic and space-charge-limited conduction (SCLC) models. In HRS, the voltage sweeps from $0\rightarrow V_{\max}=-5$ V exhibits three distinct conduction regions with slopes of $\sim$ 1.15, 1.75 and 3.56. The initial slope of $\sim$ 1.15 indicates nearly ohmic conduction ($I\propto V$) \cite{sang} where the current is governed primarily by thermally generated free carriers. As the applied voltage increases, the slope also increases to $\sim$ 1.75 suggesting a transition from ohmic conduction towards trap-controlled SCLC \cite{harada} where the available defect states are  progressively occupied by the injected carriers . At higher voltage range, the slope further increases to $\sim$ 3.56 indicating a strong nonlinear increase in current associated with enhanced carrier injection and trap-filled space-charge effects \cite{hui}. In case of the device in LRS, the voltage sweep from $0\rightarrow V_{\max}=-5$ V exhibits two distinct conduction regions with slopes of approximately 2.10 and 1.22. The slope of $\sim$ 2.10 observed at the higher voltages is close to the theoretical SCLC value of 2 indicating SCLC dominated charge transport ($I\propto V^2$). With further progression of the voltage sweep towards the lower voltage region, the slope decreases to $\sim $1.22 indicating a transition towards nearly ohmic conduction. The observed change in the slope from $\sim$ 2.10 to $\sim$ 1.22, therefore, indicates a transition from SCLC dominated transport to near-Ohmic conduction within the LRS.

The operational stability of the device was further evaluated by measuring the retention and endurance properties of the devices and shown in Figs.~\ref{fig:CM}(c) and (d). Figure \ref{fig:CM}(c) presents the retention characteristics measured at a constant read voltage of 2.5 V for 3000 s. The SET and RESET states remain distinguishable throughout the measurement period with the current maintained at approximately 17--18 mA for the LRS and 7.8 mA for the HRS. The sustained separation between the two current levels indicates that the programmed resistance states remain distinguishable over the investigated duration. Furthermore, the endurance characteristics presented in Fig.~\ref{fig:CM}(d) demonstrate the switching performance over 200 consecutive cycles. The LRS and HRS currents remain separated during repeated electrical operation with average current levels of approximately 17.93 and 7.83 mA, respectively. Although some cycle-to-cycle fluctuations and occasional outlying values are observed, the two resistance states remain distinguishable throughout the measured cycles indicating a reproducible resistive switching behaviour. 

To further assess the variability of the switching currents, the corresponding current distributions were analyzed and are depicted in Figs.~\ref{fig:CM}(e) and (f). Figure~\ref{fig:CM}(e) shows the RESET current distribution corresponding to the HRS which exhibits a mean current of approximately 7.93 mA. Fig.~\ref{fig:CM}(f) presents the SET current distribution corresponding to the LRS with a mean current of $\sim$ 17.95 mA. Although a small number of deviations are evident, the distributions are centred around their respective mean values, consistent with the fluctuations observed in the endurance characteristics. Collectively, the retention and endurance measurements along with the corresponding current-distribution analysis demonstrates the sustained distinguishability of the HRS and LRS over 3000 s and 200 consecutive switching cycles, respectively. The clear separation between the SET and RESET current distributions further supports the reproducibility of the resistance state modulation underscoring the suitability of the Ag/VO$_2$/Si device for non-volatile RS applications.
	 
The bipolar RS behaviour of the Ag/VO$_2$/n$^{++}$-Si device may be tentatively ascribed to the electric field driven migration and redistribution of oxygen vacancies within the VO$_2$ layer. A similar oxygen vacancy mediated filamentary switching model has been discussed in our previous study of Ag/VO$_{2-x}$/Si devices \cite{koushik, dip}. Under negative bias applied to the Ag top electrode positively charged oxygen vacancies ($V_{\mathrm{O}}^{\bullet\bullet}$) moves towards the negatively biased electrode and accumulate along preferential conduction pathways. With increasing applied voltage these vacancy rich regions may progressively connect to each other to form a conductive filament thereby facilitating electron transport through the oxide layer and driving the device from the HRS to the LRS during the SET process. During the subsequent positive bias sweep, the reversed electric field redistributes the vacancies and weaken or partially rupture the previously formed conductive pathway resulting in a transition back to the HRS (RESET process). The gradual evolution of current and the nonlinear transport characteristics are consistent with progressive modulation of defect-assisted conduction pathways. The retention and endurance measurements further demonstrate that the two resistance states remain distinguishable over the investigated time and switching cycles.

\subsection{Artificial Synaptic behaviour of the Ag/VO$_2$/n$^{++}$-Si Memristor}

The progressive modulation of electrical conductance of Ag/VO$_2$/n$^{++}$-Si device under successive voltage stimuli allows synaptic plasticity emulation for applications in the field of neuromorphic computing.  Synaptic plasticity representing activity dependent change of synaptic connection strength in biological neural systems fundamentally plays the role in learning and memory \cite{rajesh, priya}. The strengthening and weakening of synaptic efficacy are commonly connected with long-term potentiation (LTP) and long-term depression (LTD), respectively. To investigate the artificial synaptic behaviour of the fabricated Ag/VO$_2$/n$^{++}$-Si device, electrical voltage pulses was sequentially applied while monitoring the corresponding current response.

\begin{figure*}[t]
    \centering
    \includegraphics[width=0.7\textwidth]{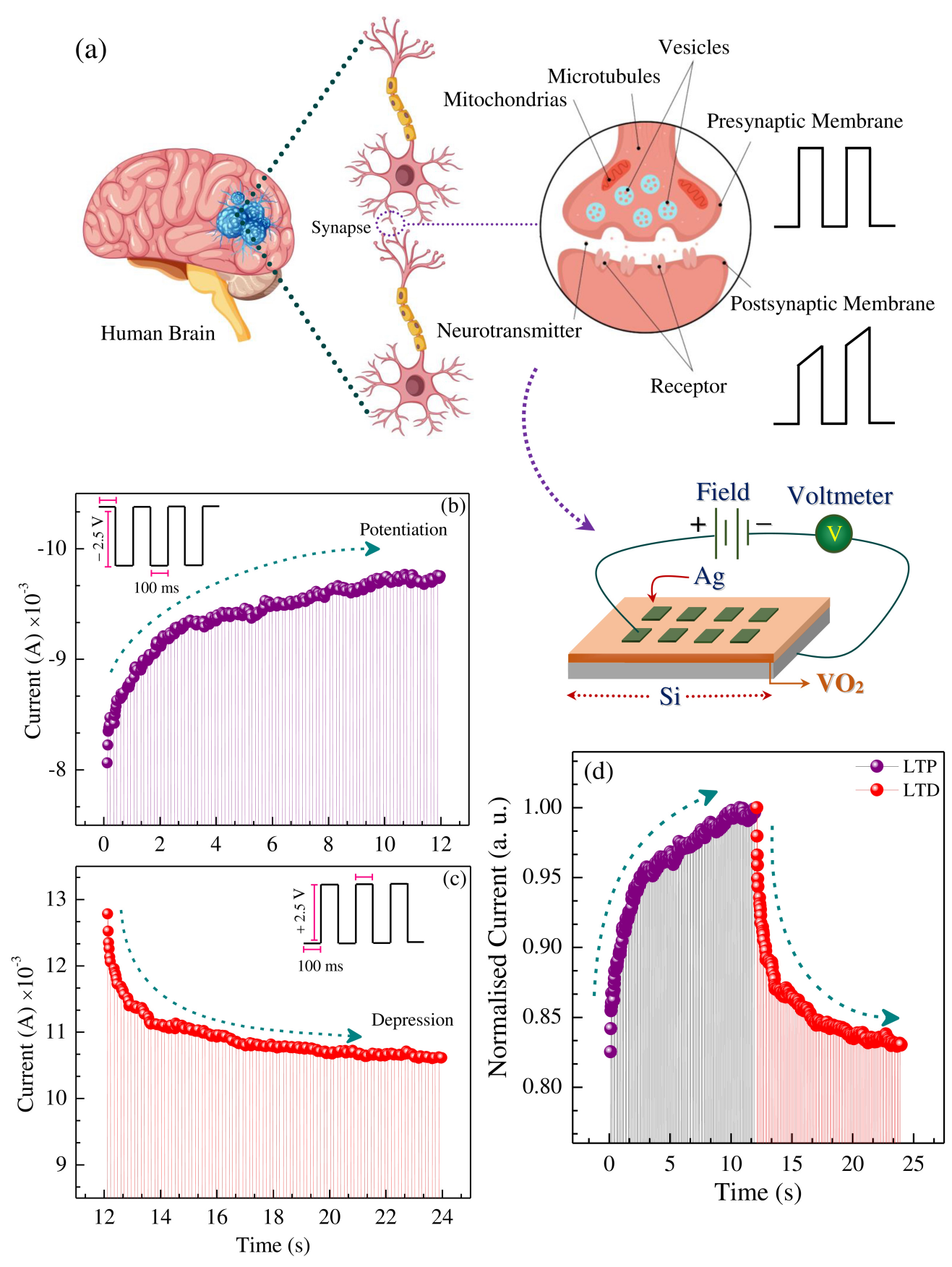}
    \caption{Biological synapse and artificial synaptic behaviour of the
    Ag/VO$_2$/Si device. (a) Schematic illustration of a biological
    synapse and its artificial synaptic counterpart. (b) Long-term
    potentiation (LTP) under successive $-2.5$ V pulses with a pulse
    width of 100 ms. (c) Long-term depression (LTD) under successive
    $+2.5$ V pulses with a pulse width of 100 ms. (d) Normalized current
    response showing reversible potentiation and depression behaviour.}
    \label{fig:LTP_LTD}
\end{figure*}

A schematic of biological synaptic process and its emulation using the Ag/VO$_2$/n$^{++}$-Si device is shown in Figure~\ref{fig:LTP_LTD}(a). Figures \ref{fig:LTP_LTD}(b) and (c) represent the LTP and LTD properties of the device, respectively. During the potentiation process, successive voltage pulses of $-2.5$ V with  100 ms pulse width were applied across the device. It is shown in Figure~\ref{fig:LTP_LTD}(b) that the device current progressively increases with increasing pulse number. This gradual enhancement of the current indicates a continuous strengthening of the synaptic state, similar to the potentiation process in biological synapses. On the contrary, under the application of successive positive voltage pulses of $+2.5$ V with the same pulse width the device current gradually decreases with successive pulses demonstrating the depression process with a progressive weakening of the synaptic state and is shown in Figure~\ref{fig:LTP_LTD}(c).

The corresponding normalized current response is presented in Figure~\ref{fig:LTP_LTD}(d) where a continuous increase in the normalized current is observed during potentiation followed by a gradual decrease during depression. Such analog conductance modulation is highly desirable for neuromorphic computing since the synaptic weight in an artificial neural network needs to be continuously adjusted during the learning process.

\subsection{PPF}

\begin{figure*}[t]
    \centering
    \includegraphics[width=0.8\textwidth]{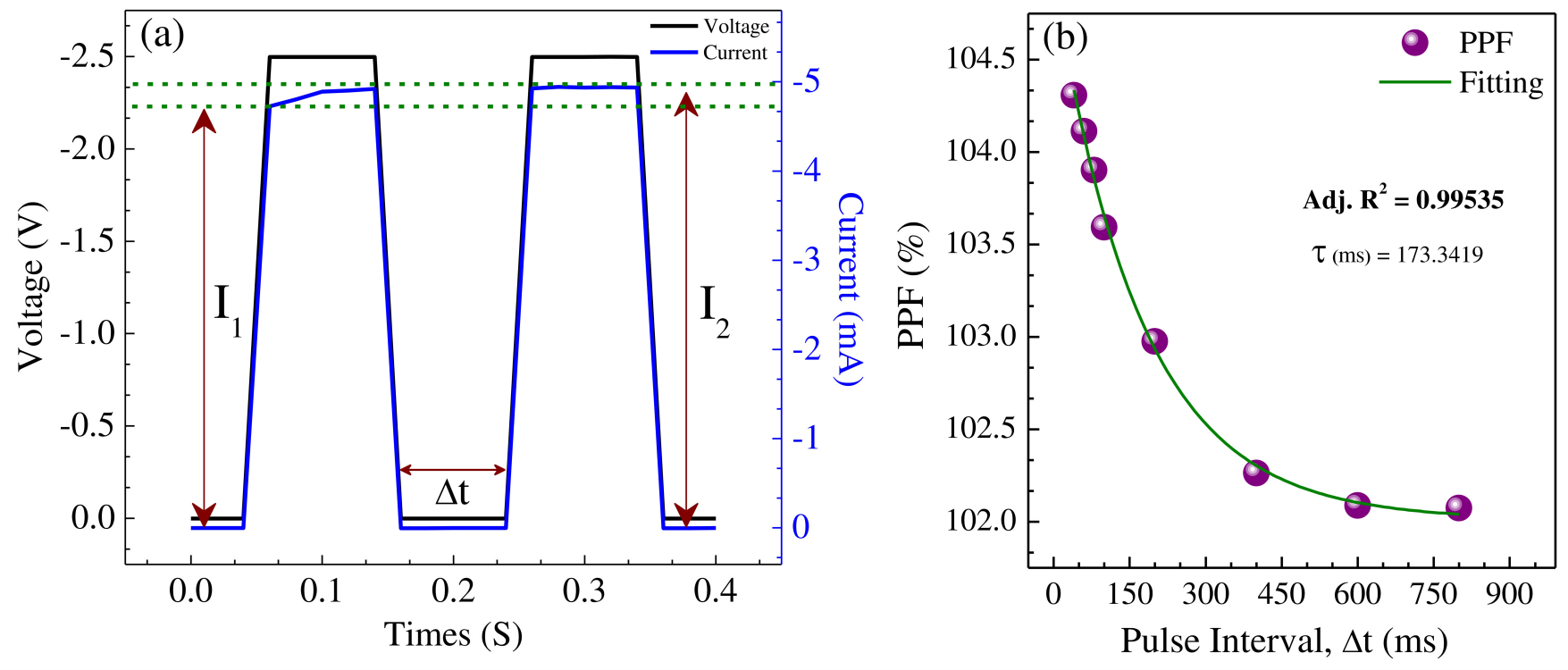}
    \caption{(a) PPF response under two successive voltage pulses of $-2.5$ V with a pulse width of 100 ms at different interpulse intervals ($\Delta t$); (b) Variation of the PPF index with interpulse interval showing a gradual decrease with increasing $\Delta t$. The solid green line represents the exponential fit.}
    \label{fig:PPF}
\end{figure*}

Paired-pulse facilitation (PPF) is an important property of short-term synaptic plasticity in artificial synaptic devices where the current response to a second electrical stimulus depends on the time interval between two consecutive pulses. Figure~\ref{fig:PPF}(a) presents the applied paired voltage pulses and the corresponding current responses of the Ag/VO$_2$/Si device under the application of two consecutive negative voltage pulses of $-2.5$ V and the corresponding current responses are denoted by $I_1$ and $I_2$, respectively. The PPF index was estimated from the ratio of the second current response to the first current response. Figure~\ref{fig:PPF}(b) illustrates the variation in the PPF index with the interpulse interval ($\Delta t$). The PPF index decreases from about 104.3\% to 102.1\% as the interpulse interval increases from $\sim$ 30 to 800 ms indicating a gradual reduction in facilitation with increasing time between two successive stimuli. This behaviour suggests that the effect induced by the first pulse persists temporarily and progressively relaxes during the interpulse interval.

The experimental data were fitted using an exponential relaxation function. Unlike fitted by double-exponential function, the data fitted by a single exponential relaxation function may be expressed as \cite{xi} 
\begin{equation}
\mathrm{PPF}(\%)=
100\left[1+C\exp\left(-\frac{\Delta t}{\tau}\right)\right]
\label{eq:PPF}
\end{equation}

where $C$ is the effective facilitation amplitude, $\Delta t$ is the interpulse interval, and $\tau$ is the characteristic relaxation time. The fitted curve exhibits an adjusted coefficient of determination of $R^2_{\mathrm{adj}}=0.99535$ with $\tau=173.34$ ms indicating that the single-exponential function provides a good description of the measured interval-dependent response \cite{yixin}. 
As evidenced from the GIXRD data, the film is monoclinic in nature. The XPS studies also indicate that along with V$^{3+}$ and V$^{4+}$ states, V$^{5+}$ state is also present in the film. The relative contributions of V$^{3+}$, V$^{4+}$ and V$^{5+}$ were quantified as 29.19, 46.41 and 24.40\%, respectively indicating coexistence of multiple vanadium oxidation states within the film.

It is well settled that  stoichiometric VO$_2$ contains V$^{4+}$ (3d$^1$) ions. As VO$_2$ film was subjected to post-deposition annealing, it contains a good proportion of V$^{5+}$ (3d$^\circ$) having an empty d--orbital which acts as uniform electron traps with high-density band. These V$^{5+}$ centers play a dominant role in carrier transport in the insulating M$_1$ phase. As a result, V$^{5+}$ capable to capture injected electrons temporarily reduces to V$^{5+}$ + e$^-$ $\rightleftarrows$V$^{4+}$. V$^{5+}$ usually segregates either at the VO$_2$--electrode interface or along the grain boundaries in the form of thin V$_2$O$_5$ rich layer with larger band gap. Once the first pulse is applied, it injects electrons into the V$^{5+}$ states leading to temporarily increase in local V$^{4+}$ polaron hopping pathways. These carriers trapped at this V$^{5+}$ is enriched at the surface directly beneath the Ag electrode forming a high work function interfacial layer and temporarily lowers down the Schottky--interfacial barrier height. After the pulse, detrapping of thermally activated electrons takes place and the electrons starts returning to V$^{5+}$ sites exponentially with time constant having a single characteristic emission rate of \(e_n = 1/\tau_{\text{trap}}\), therefore, producing a clear singly-exponential decay in conductance. Further, the role of V$^{5+}$ as physical electron traps is also corroborated by the trap-controlled SCLC mechanism. 
\subsection{STM to LTM}

Synaptic plasticity defines as the ability of biological synapses to change their respective strengths in responding to neuronal activity and plays a vital role in learning and memory formation. Based on the duration and stability of these modifications synaptic plasticity is commonly divided into two classed namely, short-term plasticity (STP) and long-term plasticity (LTP). STP involves with temporary changes in synaptic efficacy that gradually diminish after the cessation of stimulation typically persisting for seconds to minutes. In contrast, LTP is characterized by a sustained enhancement of synaptic strength that can persist over extended periods from hours to years and is commonly recognized as an important mechanism forming the basis of long term memory. The transition from transient to persistent synaptic modifications can be promoted by repeated or sustained stimulation reinforcing the synaptic response and facilitates the retention of previously acquired information. Inspired by this biological process artificial synaptic devices aim to reproduce analogous electrical responses in which repeated voltage pulses induce progressively more persistent changes in conductance  providing a platform for investigating short-term and long-term memory-like behaviour in neuromorphic systems \cite{chang, kim, guo}.

\begin{figure*}[t]
    \centering
    \includegraphics[width=0.85\textwidth]{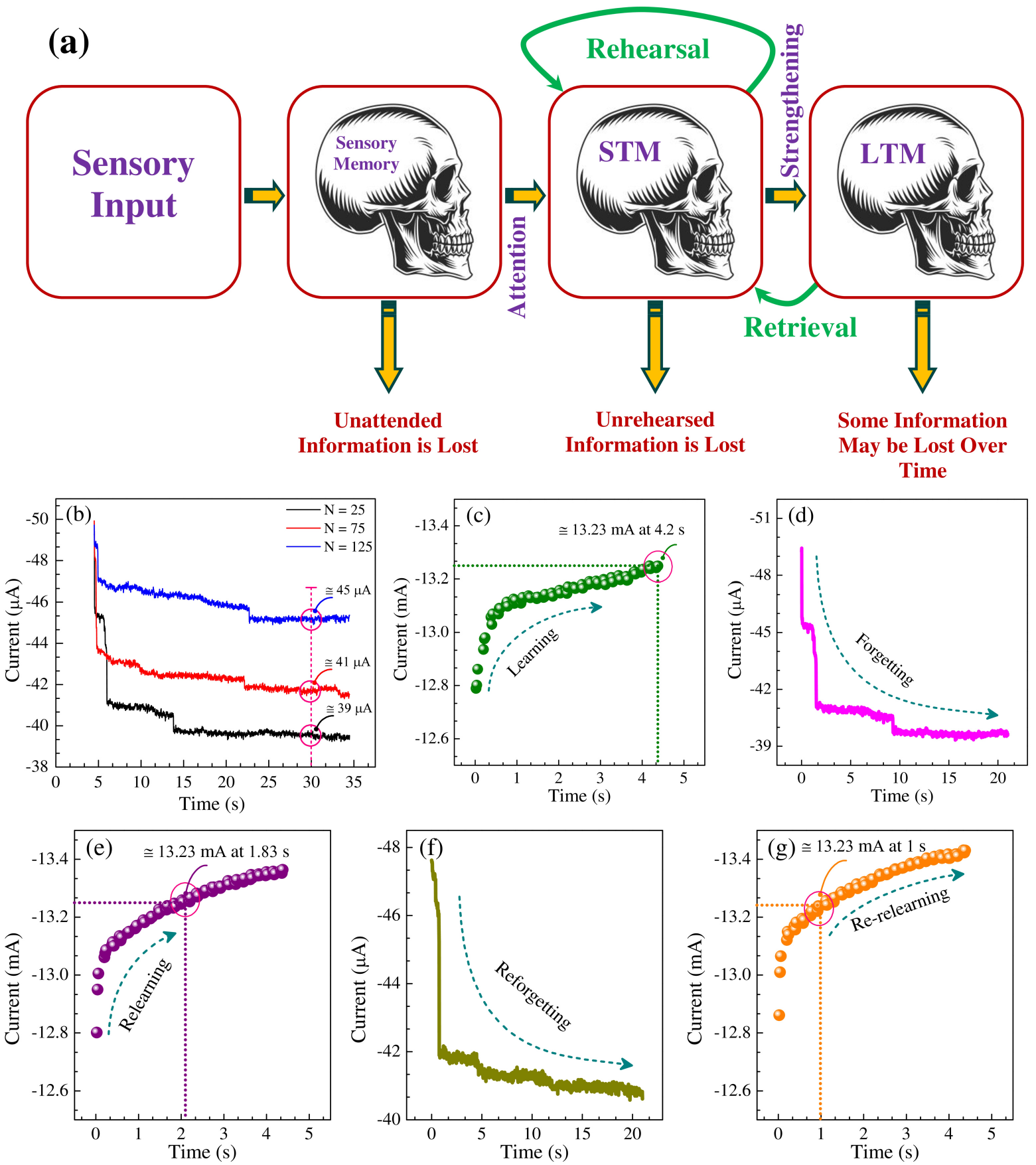}
  \caption{(a) Schematic illustration of biological memory formation, highlighting sensory memory, short-term memory (STM), long-term memory (LTM), rehearsal, and retrieval. (b) Current relaxation characteristics for different training pulse numbers ($N$). (c) Learning, (d) forgetting, (e) relearning, (f) re-forgetting, and (g) re-relearning behaviour of the Ag/VO$_2$/Si device.}
\label{fig:STM_VO2}
\end{figure*}
Fig.~\ref{fig:STM_VO2}(a) represents the biological mechanism of memory formation and retention illustrating the progression from sensory input to sensory memory, short-term memory (STM) and long-term memory (LTM). The diagram also highlights the roles of attention, rehearsal and retrieval in memory processing along with the loss of information when stimuli are unattended or unrehearsed. This biological memory model provides the conceptual basis for understanding the STM-to-LTM-like transition and the subsequent learning and forgetting behaviour demonstrated by the device.
To investigate the STM to LTM like behaviour of the device, current relaxation measurements were performed under the application of different numbers of training pulses ($N$) as shown in Fig.~\ref{fig:STM_VO2}(b). Negative voltage pulses of $-2.5$ V magnitude and  300 ms width were applied across the device and the subsequent current response was monitored at a read voltage of $-0.1$ V. The relaxation characteristics were compared for $N=25$, 75, and 125. Following the training sequence, the current magnitude gradually decreases with time where the residual current depends on the applied pulse number. After 30 s of voltage application, the current magnitudes were approximately $39$, $41$, and $45$ $\mu$A for $N=25$, 75 and 125, respectively. The systematic increase in residual current with increasing pulse number indicates that repeated electrical stimulation produces a progressively more persistent modification of the device state. In particular. the device subjected to 125 pulses exhibits higher current retention than those subjected to 25 and 75 pulses. Since the relaxation curves do not exhibit a sufficiently clear exponential decay behaviour, the STM to LTM like response is evaluated by comparing the current relaxation characteristics and residual current after 30 s.

To further explore the memory dynamics of the device, sequential learning and forgetting measurements were performed as illustrated in Figs.~\ref{fig:STM_VO2}(c) to (g). During the initial learning stage depicted in Fig.~\ref{fig:STM_VO2}(c), the repeated electrical stimulation results in a gradual increase in the current magnitude reaching approximately 13.23 mA within 4.2 s. This progressive enhancement of the current response represents the acquisition of an electrically induced memory state. Subsequently,  the applied stimulation was withdrawn and the device current gradually decreases with time demonstrating the forgetting behaviour and is shown in Fig.~\ref{fig:STM_VO2}(d). After completion of this relaxation period the same learning stimulation was applied again to investigate the relearning response. Interestingly, the Fig.~\ref{fig:STM_VO2}(e) depicts that the device reaches the same current level of $\sim$ 13.23 mA within only 1.83 s, considerably shorter than the 4.2 s required during the initial learning stage. This accelerated response suggests that a portion of the previously induced electrical state remains within the device even after the forgetting process facilitating faster recovery of the acquired response.

To further examine the reproducibility of this memory behaviour another forgetting stage was introduced by withdrawing the electrical stimulation. The gradual decreasing trend in current magnitude as indicated in Fig.~\ref{fig:STM_VO2}(f) again shows the re-forgetting process. Subsequently, the application of the learning stimuli results in a further enhancement of the device current reaching approximately 13.23 mA within just 1 s . This significantly reduced learning time, shown in Fig.~\ref{fig:STM_VO2}(g) compared with both the initial learning and relearning stages demonstrates the re-relearning capability of the device. The progressive reduction in the time required to recover the same current level (4.2 s, 1.83 s and 1 s) highlights the influence of previous electrical stimulation on subsequent learning processes. Such behaviour resembles the biological memory phenomenon in which previously acquired information can be recalled or relearned more rapidly even after undergoing forgetting process.

The observed memory behaviour may be associated with the cumulative effects of charge trapping and the redistribution of oxygen vacancy related defects within the VO$_2$ film. During successive negative voltage pulses carrier injection and the applied electric field may progressively modify the local charge distribution and defect configuration resulting in a more persistent electrical state. During the forgetting and re-forgetting stages partial relaxation of trapped charges and redistribution of mobile defects may lead to a gradual reduction in current. However, subsequent electrical stimulation can restore the previously established conduction state leading to relearning and re-relearning with progressively shorter response times. This suggests that a fraction of the electrically induced modification persists even after the relaxation stages and facilitates subsequent memory recovery. Overall, the pulse dependent current retention and the successive learning, forgetting, relearning, re-forgetting and re-relearning responses demonstrate the ability of the Ag/VO$_2$/Si device to exhibit historyndependent electrical memory dynamics highlighting its ability for implementing adaptive memory functionalities in neuromorphic computing systems.

The RS with volatile and non-volatile nature and its tunability allows a single device to mimic the memory forms of the biological brain. To be precise, such nature of the RS depends on the conducting filament (CF) and its lifetime; shorter for volatile RS whereas the longer lifetime indicates non-volatile RS. Multiple step-like and plateau in current during the relaxation process may be due to overlapped fast and slow mechanisms. It is observed here that the current decays very quickly immediately after the end of voltage pulse followed by a slower decay in the form of plateau. This is due to various volatile processes namely, charge detrapping, local thermal dissipation and interfacial polarization and may probably correspond to rapid Ag reflux from thinnest CF. Once this process ends the current remained nearly constant leading to a plateau due to temporary holding ions, oxygen vacancies may be due to Ag out-diffusion from the thicker part of CF in the form of a metastable state.  A secondary step down over relatively longer timescales is due to slower diffusion processes of charge species leading to a non-volatile plateau. The nature of variation is very similar to  biological memory where also a rapid decay in memory initially is observed followed by its slow long decay.

The \(\text{V}^{5+}\) present in the film may be responsible for such a staircase variation of relaxation behavior due to presence of localized defect states  including the oxygen vacancies at different energy depths within the bandgap. Initially, fast decay is due to quick carrier release from shallow traps and capacitive discharge. Afterwards, plateau and slow secondary decay is controlled by the carriers trapped in the deeper \(\text{V}^{5+}\) states or may be due to slower back diffusion of intercalated ions, having longer detrapping time constants \cite{Mousam}. Multiple step-like and plateau in current during the relaxation process may be due to overlapped fast and slow mechanisms. Fast decay  i.e. STP takes place immediately after the end of voltage pulse due to various volatile processes namely, charge detrapping, local thermal dissipation and interfacial polarization release causing it to relax quickly leading a sharp current drop initially. Once this process ends, the current remains nearly constant leading to a plateau that may be due to temporary holding ions, oxygen vacancies in the form of a metastable state. A secondary step down over relatively longer timescales is due to slower diffusion processes of charge species leading to a non-volatile plateau.

\section{Application}\label{sec3}

\subsection{Pavlovian Associative Learning}

\begin{figure*}[t]
    \centering
    \includegraphics[width=0.7\textwidth]{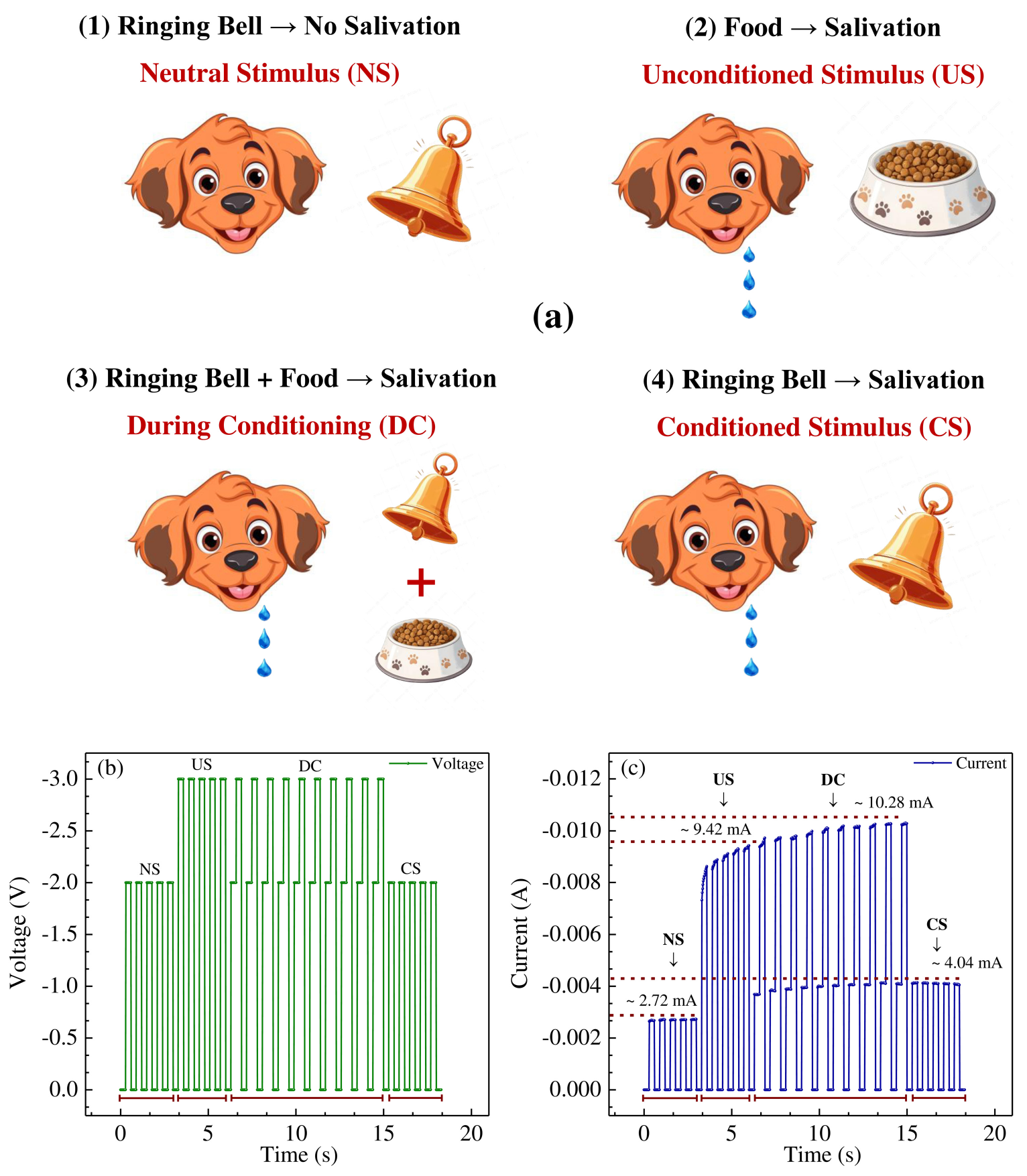}
   \caption{Pavlovian associative learning behaviour of the Ag/VO$_2$/Si device. 
(a) Schematic representation of the classical conditioning process, illustrating 
the neutral stimulus (NS), unconditioned stimulus (US), conditioning process (DC), 
and conditioned stimulus (CS). (b) Applied voltage pulse sequence corresponding 
to the NS, US, DC and CS stages. (c) Corresponding current response of the 
Ag/VO$_2$/Si device, showing the evolution of the device response during 
conditioning and the enhanced response to the previously neutral stimulus 
after conditioning.}
\label{Pavlov}
\end{figure*}

Classical conditioning represents a fundamental form of associative learning in which an initially unrelated stimulus acquires the ability to evoke a response through repeated association with another stimulus. The well-known Pavlovian experiment provides a simple example of this learning process. In this biological system, food naturally induces salivation and, therefore, serves as the unconditioned stimulus (US) whereas the sound of a bell initially acts as a neutral stimulus (NS). Repeated presentation of the bell together with food establishes an association between the two stimuli. After sufficient conditioning the bell alone can evoke salivation and consequently functions as a conditioned stimulus (CS) producing a conditioned response (CR).This associative learning mechanism has motivated for development of neuromorphic devices emulating learning behaviour in biological systems \cite{tan, minsu}. In the present study, the Ag/VO$_2$/Si device was employed to mimic Pavlovian conditioning by associating a previously neutral electrical stimulus with a stronger stimulus thereby reproducing an artificial analogue of associative learning in a biological brain. Inspired by this biological learning mechanism, neuromorphic devices have been explored to reproduce stimulus association and learning functionalities. In this case, the device was utilized to demonstrate an artificial Pavlovian conditioning process based on the evolution of its electrical response. The schematic representation of the biological conditioning process and its corresponding device implementation is presented in Figure~\ref{Pavlov}(a). The electrical pulse sequence employed for emulating the associative learning process is illustrated in Figure~\ref{Pavlov}(b). A voltage pulse of $-2$ V was assigned as the NS and higher amplitude pulse of $-3$ V was considered as the US. Prior to conditioning, the application of the NS results in a current of $\sim$ $2.72$ mA whereas the US produced a substantially larger current response of approximately $9.42$ mA shown in Figure~\ref{Pavlov}(c). This difference in response establishes the initial electrical states corresponding to the neutral and unconditioned stimuli. To establish the association between the two stimuli, the device was subjected to repeated conditioning pulses represented by the DC stage indicated in Figure~\ref{Pavlov}(b). During this process, the electrical stimulation associated with the NS and US was repeatedly applied to the device and the resulting current was continuously monitored.  A progressive modification of the device response was observed with successive conditioning pulses. The current gradually increased during the conditioning stage  shown in Figure~\ref{Pavlov}(c) and achieved a maximum value of approximately $10.28$ mA . Such evolution of the electrical response indicates that repeated stimulation can progressively alter the internal state of the device thereby providing an electrical analogue of the learning process. After completion of the conditioning process the device was stimulated only with the previously neutral $-2$ V pulse. Interestingly, the same stimulus now generated a current of approximately $4.04$ mA compared to only $2.72$ mA before conditioning. Thus, repeated association with the stronger stimulus results in an enhanced response to the previously neutral stimulus. This behaviour closely resembles the basic principle of Pavlovian conditioning where the bell initially incapable of inducing salivation acquires the ability to evoke a response after repeated association with food. The increase in the NS-induced current following the conditioning process demonstrates the ability of the Ag/VO$_2$/Si device to emulate an elementary associative learning function. The device response is, therefore, not determined solely by the instantaneous applied stimulus but also influenced by its previous electrical stimulation history. Such history dependent modulation of the device state is an important characteristic for neuromorphic systems where information from previous stimuli needs to be incorporated into subsequent responses. The demonstrated Pavlovian conditioning behaviour, therefore, highlights the potential of the Ag/VO$_2$/Si device for implementing artificial learning and memory functions in neuromorphic computing architectures.

\subsection{Artificial nociceptor for neuromorphic sensory systems}

\begin{figure*}[t]
    \centering
    \includegraphics[width=0.85\textwidth]{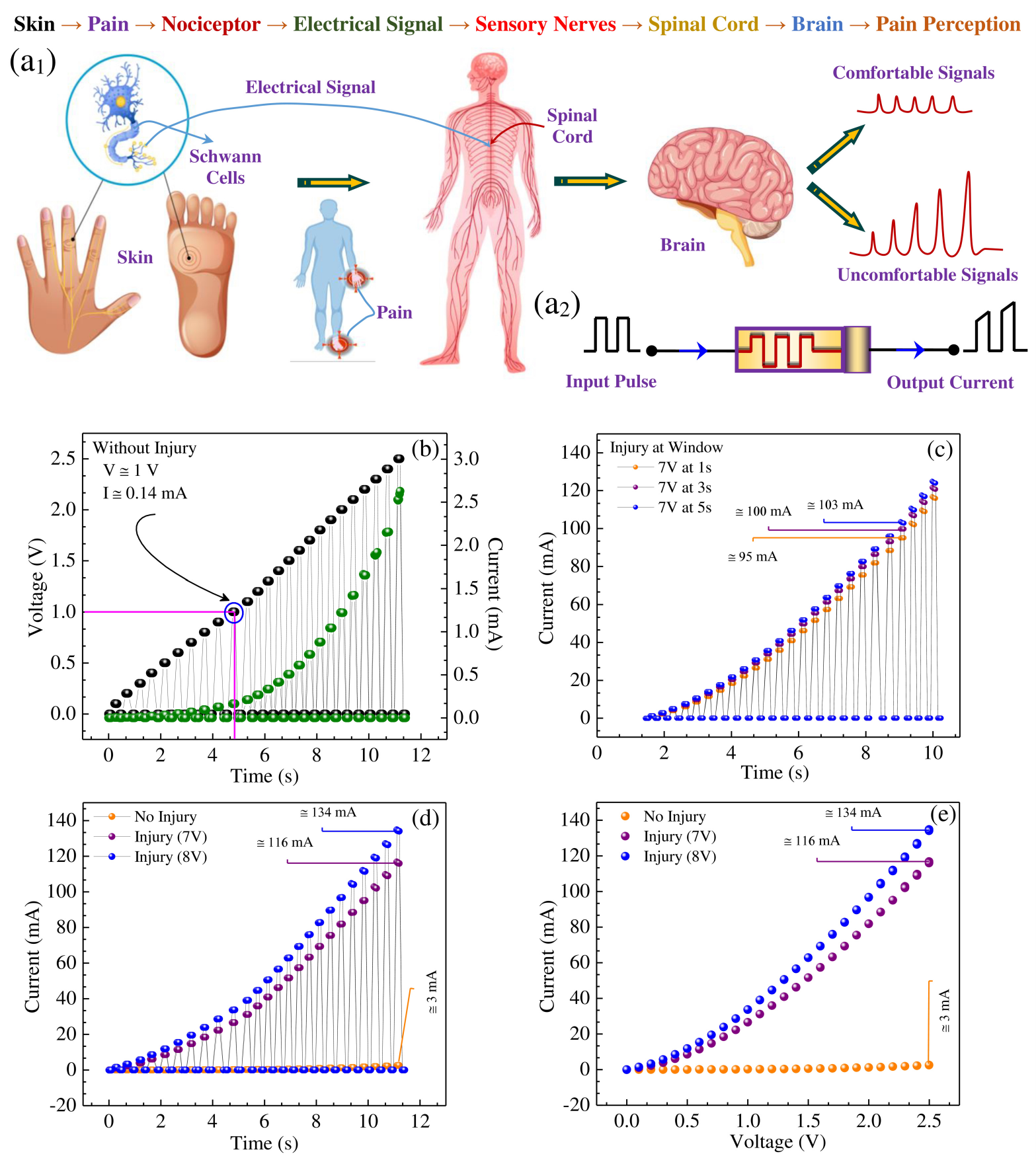}
   \caption{Nociceptor for neuromorphic sensory systems using the Ag/VO$_2$/Si device - (a) A schematic of nerve impulse propagation; (b) Threshold response of the artificial nociceptor to voltage pulses illustrating threshold voltage identification of V$_{th}$ and threshold current I$_{th}$; (c) $I-t$ characteristics under injury conditions for 7 V input pulses applied at time intervals of 1, 3 and 5 s; (d) Comparative $I-t$ under no injury and injury conditions at input voltages of 7 and 8 V; (e)  Current response of artificial nociceptor to voltage pulse ranging from 0.1 to 2.5 V before and after injury.}
\label{fig:NC_VO2_1}
\end{figure*}

Nociception is a fundamental sensory process through which biological systems identify and react to significantly harmful stimuli. Specialized sensory neurons known as nociceptors are responsible for detecting noxious stimuli e.g. intolerable thermal, mechanical and chemical stimulation. Upon stimulation beyond a characteristic activation threshold nociceptors generate electrical signals that are finally transmitted through peripheral sensory neurons to the brain through the spinal cord where the sensation of pain is processed. Importantly, nociceptors can exhibit enhanced sensitivity producing stronger responses to subsequent stimuli following tissue injury. This phenomenon generally referred to as nociceptor sensitization enables biological systems to distinguish between normal environmental conditions and potentially damaging stimuli. Inspired by this biological mechanism, artificial nociceptors have been developed to reproduce threshold-dependent activation and injury induced enhancement of electrical responses in electronic device \cite{Yoon2018,Kim2018,Dev2020,Kwon2024}.

The biological nociception mechanism and its electrical emulation using the Ag/VO$_2$/Si device are schematically illustrated in [Fig.~\ref{fig:NC_VO2_1}(a). To investigate the threshold dependent response under the initial uninjured condition the temporal evolution of the device voltage and current was monitored [Fig.~\ref{fig:NC_VO2_1}(b)]. The device exhibits a characteristic activation threshold with a threshold voltage $V_{\mathrm{th}} = 0.99\mathrm{V}$ and a corresponding threshold current $I_{\mathrm{th}} = 0.12~\mathrm{mA}$. Below this threshold the current remains relatively low, whereas a pronounced increase in current occurs upon reaching the activation condition. This threshold-dependent response provides the basis for distinguishing between non injurious and potentially harmful electrical stimuli \cite{Kim2018, Xia2022, Dev2020}.

The effect of injury induced sensitization was subsequently investigated by applying injury stimuli of 7 and 8 V Fig.~\ref{fig:NC_VO2_1}(c). In the absence of an injury stimulus, the device maintains a relatively low baseline current of approximately 2 mA. The current response increases substantially with time under the application of 7 and 8 V injury stimuli reaching $\sim$ 117 and 134 mA, respectively. The higher current obtained after 8 V stimulus indicates that the magnitude of the electrical response depends on the intensity of the preceding injury stimulus. Thus, the device exhibits an enhanced electrical response following stronger stimulation, analogous to injury-induced sensitization in biological nociceptors \cite{Yoon2018, Kim2018, Xia2022}.

The influence of injury duration was further examined by applying a constant injury voltage of 7 V for 1, 3 and 5 s and is shown in  Fig.~\ref{fig:NC_VO2}(d). The current response increases progressively with time for all three conditions with the 5 s stimulation producing the highest current followed by the 3 and 1 s conditions. At the end of the measurement, the corresponding current values are approximately 124, 122 and 116 mA, respectively. Although the difference between the 3 and 5 s conditions is relatively small, the overall trend suggests that the electrical response is also influenced by the duration of the injury stimulus. This behaviour indicates that the device response can be modulated through both the amplitude and duration of the applied injury stimulus \cite{Kim2018, Dev2020}.

The corresponding current voltage characteristics under uninjured and injured conditions are presented in Fig.~\ref{fig:NC_VO2}(e). Without injury the device exhibits a relatively low current throughout the investigated voltage range. However, under 7 and 8 V injury stimulation, the current increases significantly reaching about 117 and 134 mA, respectively at an applied voltage of 2.5 V. The enhanced current response after injury demonstrates that the electrical state of the device is modified by the preceding stimulus and the modified state is retained during the subsequent I–V measurement. The larger response following 8 V stimulation further confirms the dependence of the device response on injury intensity.

The Ag/VO$_2$/Si device exhibits threshold-dependent activation and an enhanced current response following injury stimulation. The increase in current with injury voltage and the variation in response with stimulus duration indicate that the electrical properties of the device rely on the history and the applied stimulus parameters. This behaviour is consistent with the sensitization response reported for previously developed memristive nociceptors in which electrical responses are modulated by prior stimulation \cite{Zhang2019, Yoon2018,Kim2018, Dev2020}. The observed response modulation in the sol–gel-derived VO$_2$ device provides an experimental basis for its application in artificial nociceptive sensing and neuromorphic sensory systems.

\subsection{Morse Code Recognition}

\begin{figure}[t]
    \centering
    \includegraphics[width=\columnwidth]{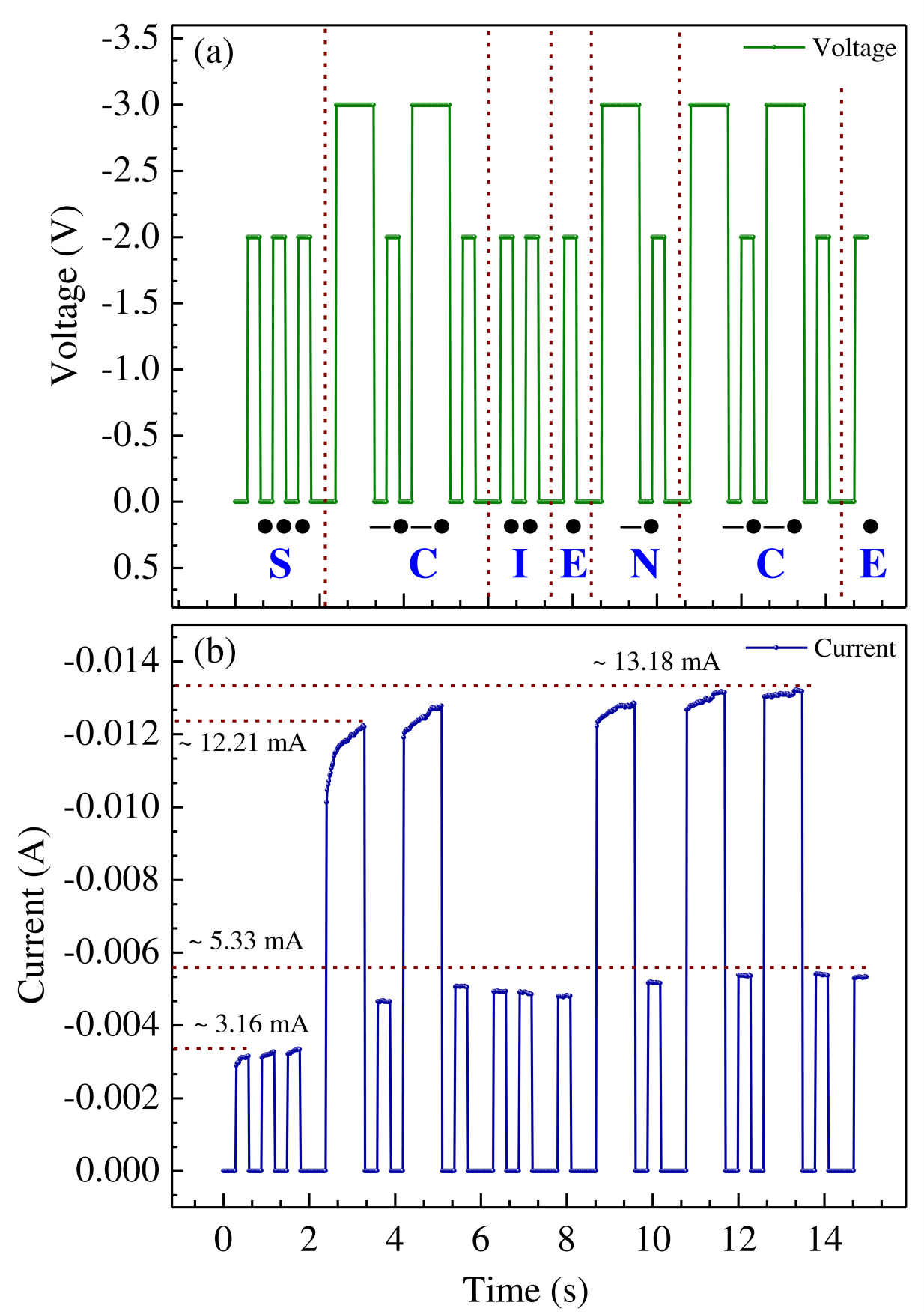}
   \caption{Morse-code-based information processing using the Ag/VO$_2$/Si
device. (a) Applied voltage pulse sequence encoding the word ``SCIENCE''
according to its corresponding Morse-code pattern, where short and long
pulses represent dots and dashes, respectively. (b) Corresponding current
response of the device, showing distinct current levels for the dot and
dash signals and enabling recognition of the encoded information.}
\label{Morse}
\end{figure}

To further investigate the information processing ability of the Ag/VO$_2$/Si device, experiment on Morse-code-based signal recognition was performed. Morse code is a communication scheme in which alphabetic characters are represented by combinations of two fundamental signal units namely, a short pulse (dot) and a long pulse (dash). By translating these symbols into electrical voltage pulses, different information patterns can be encoded and subsequently identified from the corresponding device response. In the present study, the Ag/VO$_2$/Si device was employed to encode the word ``SCIENCE'' using its corresponding Morse-code sequence. The applied voltage pulse pattern and the resulting current response are presented in Figures~\ref{Morse}(a) and (b). During the information-encoding process, voltage pulses of $-2$  and $-3$ V were designated as dot (.) and dash (-) signals, respectively \cite{jiang}. The short and long voltage pulses were arranged according to the standard Morse-code representation of each letter. The encoded sequence was constructed by converting the individual letters of "SCIENCE'' into their respective Morse patterns. Accordingly, the letters S'', C'', I'', E'', N'', C'' and E'' were represented by the pulse sequences ...'', -.-.'', ..'', .'', -.'', -.-.'', and ``.'', respectively. The resulting voltage pulse sequence is shown in Figure~\ref{Morse}(a) where the short and long pulses are clearly distinguishable according to their duration. The corresponding current response of the Ag/VO$_2$/Si device is presented in Figure~\ref{Morse}(b). The application of the short $-2$ V pulses produces current responses of approximately $3.16$ mA whereas, the longer $-3$ V pulses generate substantially higher current responses reaching approximately $12.21$--$13.18$ mA. The distinct current levels associated with the two types of electrical stimuli signifies a clear differentiation between the dot and dash signals. As the voltage pulses were sequentially applied according to the Morse-code pattern, the device generated corresponding current patterns that preserved the information contained in the input signal. The successful reproduction of the word ``SCIENCE'' sequence demonstrates that the Ag/VO$_2$/Si device can distinguish between different electrical pulse patterns and convert them into distinguishable current responses. Thus, the device exhibits the capability to encode information through electrical stimuli and represent the encoded information in its current response. Such pulse-dependent signal discrimination and pattern recognition by sol--gel-grown VO$_2$-based devices makes it a promising candidate for implementing neuromorphic information-processing and hardware-based communication functions.

\subsection{Handwritten Digit Recognition and Artificial Neural Network}

To evaluate the neuromorphic computing ability of the Ag/VO$_2$/Si  device, an experiment was performed by handwritten digit recognition with the help of the Modified National Institute of Standards and Technology (MNIST) database. The experimentally measured nonlinear conductance of the VO$_2$ memristive device LTP and LTD was utilized to revise the synaptic weights of an artificial neural network (ANN)  where the input patterns of handwritten digits were obtained from the MNIST database. The ANN architecture consists of an input layer with 784 neurons with 512 neurons having one hidden layer and an output layer comprising 10 neurons acts as a zero-to-nine digit classifier, as shown in Figure~\ref{MNIST}(a).

\begin{figure*}[]
    \centering
    \includegraphics[width=0.85\textwidth]{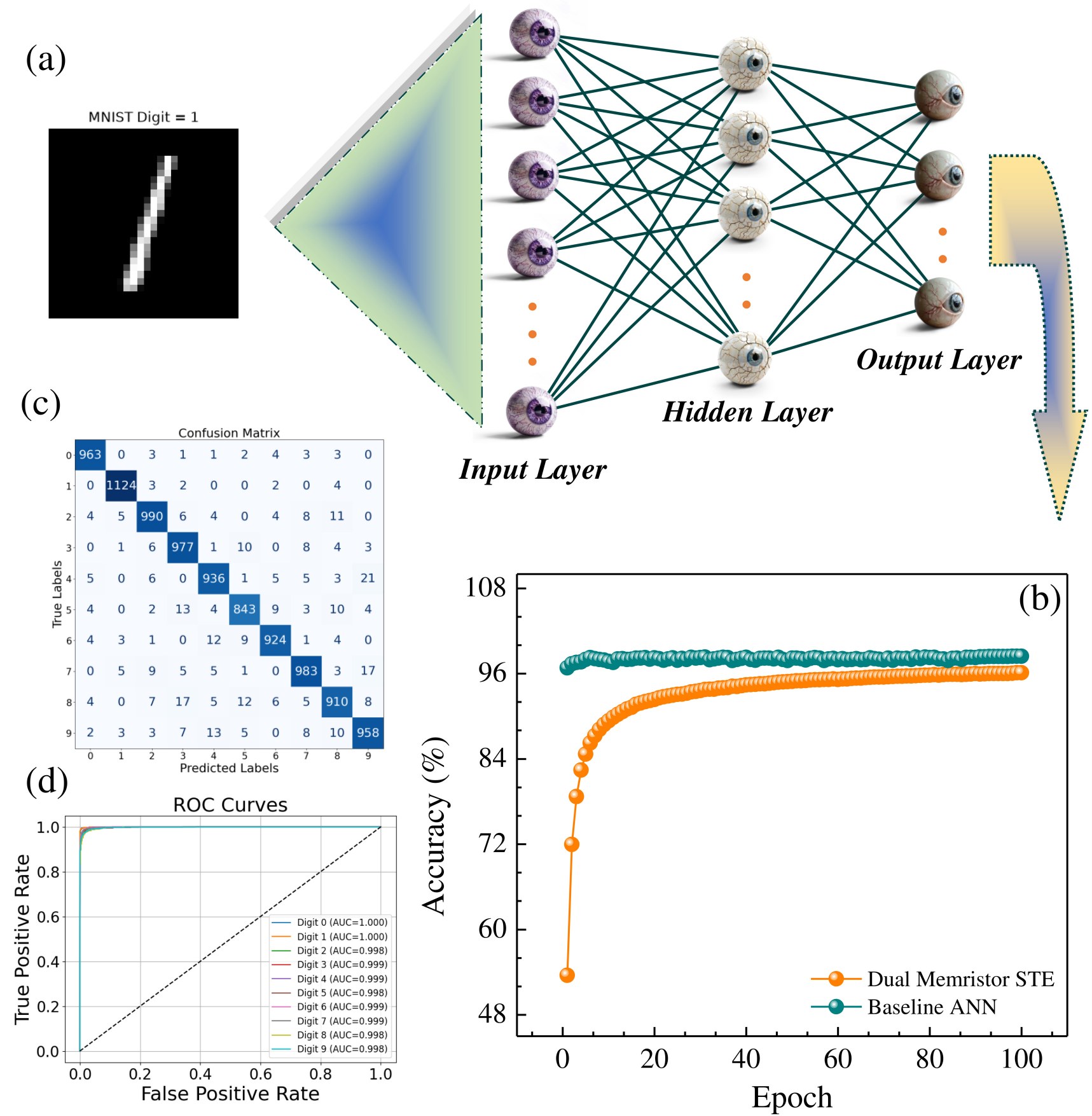}
    \caption{(a) A schematic of MNIST handwritten digit recognition process using this neuromorphic system; (b) Training accuracy evolution over 100 epochs with five-point averaging without Baseline ANN; (c) Confusion matrix and (d) ROC curve.}
    \label{fig:DR_VO2_1}
\end{figure*}

In a memristive-based ANN, the synaptic weights are determined by the experimentally measured conductance--pulse dependence. Since the measured conductance ($G_{\mathrm{meas}}$) values are only at integer numbers of programming pulses ($N_p$), a discrete forward and smooth-gradient Straight-Through Estimation (STE) approach is employed for updating the ANN weights. Following this algorithm, a differentiable surrogate function $\widetilde{G}(\cdot)$ with respect to a latent continuous variable is constructed from the experimentally measured conductance data. The synaptic weight may, therefore, be written as
\begin{equation}
    w_{ij} = \widetilde{G}(z_{ij}),
\end{equation}
where $z_{ij}$ denotes the continuous latent pulse variable related with the synaptic weight connecting neuron $i$ to neuron $j$ and may be written as
\begin{equation}
    z_{ij} \in [0,N_{\max}],
\end{equation}
where $N_{\max}$ is the maximum number of programming pulses.

The LTP model function is utilized here to define the differentiable surrogate function $\widetilde{G}(\cdot)$ as \cite{Zhu},
\begin{equation}
\widetilde{G}(z_{ij}) =
G_0 + A\left(1-e^{-\frac{z_{ij}}{\tau}}\right),
\end{equation}
where the LTP nonlinearity $\tau = 12.369013042122612$, $G_0 = G_{\min}$, and
\begin{equation}
A =
\frac{G_{\max}-G_{\min}}
{1-e^{-\frac{N_{\max}}{\tau}}}.
\end{equation}
Here, $G_{\max}$ and $G_{\min}$ are estimated from the experimentally measured conductance ($G_{\mathrm{meas}}$). During the forward pass, the weights are selected from the measured conductance look-up table after mapping the latent pulse variable to an integer programming pulse count:
\begin{equation}
N_{p,ij} =
\left[ \mathrm{round}(z_{ij}) \right]_{0}^{N_{\max}}.
\end{equation}
During backpropagation, the smooth physics-informed gradient
\begin{equation}
\frac{d\widetilde{G}}{dz}
=
\frac{A}{\tau}e^{-z/\tau}
\end{equation}
with reference to the latent pulse variable $z$ is computed for updating the respective weights. The loss gradient ($L$) with respect to the latent pulse variable is calculated using the chain rule and in this case, the latent pulse variable is updated using gradient descent as
\begin{equation}
z_{ij}^{(t+1)}
=
z_{ij}^{(t)}
-
\eta
\frac{\partial L}{\partial w_{ij}}
\frac{d\widetilde{G}(z_{ij}^{(t)})}{dz_{ij}},
\end{equation}
where $t$ denotes the training iteration.

The ANN was trained using 60,000 handwritten digit images and tested using 10,000 unseen samples to estimate the pattern recognition accountablity. The experimentally obtained conductance characteristics of the sol--gel-derived VO$_2$ memristor, shown in Figure~\ref{MNIST}(b), enable a recognition accuracy of approximately 90\% for the single-memristor configuration. A tradditional ANN can handle positive and negative weights at the time of its training phase. However, since the conductance of a memristor is always a positive quantity, a single-memristor-based ANN is compelled to consider the positive weights only thereby limiting the pattern recognition accuracy. The use of two memristors facilitates the implementation of negative weights through differential encoding. The forward-pass weight is calculated using the expression

\begin{equation}
w_{ij}
=
\alpha
\left[
G_{\mathrm{meas}}
\left(
\left[\mathrm{round}(z_{ij}^{+})\right]_{0}^{N_{\max}}
\right)
-
G_{\mathrm{meas}}
\left(
\left[\mathrm{round}(z_{ij}^{-})\right]_{0}^{N_{\max}}
\right)
\right].
\end{equation}

The smooth gradient with referenceto the latent pulse variable
$z \in \left\{z_{ij}^{+},z_{ij}^{-}\right\}$ is used for refreshing the respective weights during backpropagation. Thus,

\begin{equation}
\frac{d\widetilde{G}}{dz_{ij}^{+}}
=
\alpha
\frac{\partial L}{\partial w_{ij}}
\frac{A}{\tau}
e^{-z_{ij}^{+}/\tau},
\end{equation}

and

\begin{equation}
\frac{d\widetilde{G}}{dz_{ij}^{-}}
=
-\alpha
\frac{\partial L}{\partial w_{ij}}
\frac{A}{\tau}
e^{-z_{ij}^{-}/\tau}.
\end{equation}

The differential encoding significantly improves the recognition accuracy to approximately 96\%, as shown in Figure~\ref{MNIST}(b) approaching the ideal performance of 98\% achieved by the standard 784--512--10 classification network, represented by the red curve in the figure. The confusion matrix shown in Figure~\ref{MNIST}(c) demonstrates hardly any misclassifications for the individual handwritten digits, further supproted by the corresponding individual receiver operating characteristic (ROC) curves presented in Figure~\ref{MNIST}(d). The area under the curve (AUC) for every digit indicates a high classification performance with the AUC values accounting greater than 99\% of the total area. This recognition performance ensures the capability of the VO$_2$-based memristive devices for implementing hardware-oriented neural networks highlighting its applicability for neuromorphic pattern recognition applications.

\section{Conclusion}

\label{sec3}

In summary a sol–gel-grown VO$_2$-based Ag/VO$_2$/Si device demonstrates a multifunctional platform for resistive switching and bio-inspired neuromorphic computing. Structural and chemical characterizations confirm the formation of predominantly monoclinic VO$_2$ with mixed vanadium oxidation states and defect related oxygen species providing a chemically non-ideal environment and influencing the electrical response. The device exhibits bipolar analog resistive switching with gradual SET and RESET transitions under opposite voltage polarities together with reproducible operation over 200 switching cycles and distinguishable resistance states for 3000 s. The observed transport characteristics indicate different conduction regimes in the high and low resistance states consistent with defect assisted charge transport and the progressive modulation of conductive pathways.

On the other hand, a systematic conductance modulation enables  emulation of multiple synaptic functionalities including long term potentiation, long term depression and paired pulse facilitation with a characteristic relaxation time of 173.34 ms. Pulse dependent current retention and successive learning, forgetting, relearning, re-forgetting and re-relearning responses further demonstrate the history dependent memory dynamics of the device. Beyond elementary synaptic plasticity, the device reproduces Pavlovian associative conditioning through an enhanced response to a previously neutral electrical stimulus following repeated conditioning. The ability of the device to discriminate electrical pulse patterns is additionally demonstrated through Morse code-based encoding of the word ``SCIENCE''. Furthermore, the experimentally obtained conductance characteristics are employed in an artificial neural network for MNIST handwritten-digit recognition, achieving an accuracy of approximately 96\% in a single memristor configuration. These results establish sol–gel-derived VO$_2$ as a promising active material for integrating resistive switching, synaptic plasticity, associative learning and hardware oriented pattern recognition opening opportunities for multifunctional neuromorphic devices and adaptive information processing architectures.


\section*{Acknowledgements}

Authors wish to acknowledge Professor Mrinmay Mukhopadhyay for providing x-ray  facility. The authors also acknowledge Dr.Ramkrishnadeb Das for GIXRD measurements and Mr. Debraj Dey for XPS and FE-SEM measurements. The first author wishes to acknowledge University Grants Commission for providing the research fellowship. 


\end{document}